\documentclass[conference]{IEEEtran}
\IEEEoverridecommandlockouts
\usepackage{xargs}                      
\usepackage[colorinlistoftodos,prependcaption,textsize=small]{todonotes}
\newcommandx{\commentX}[2][1=]{\todo[inline,linecolor=blue,backgroundcolor=yellow!25,bordercolor=yellow,#1]{ #2}}
\usepackage{comment}
\usepackage{cite}
\usepackage{amsmath,amssymb,amsfonts}
\usepackage{algorithmic}
\usepackage{graphicx}
\usepackage{textcomp}
\usepackage{xcolor}
\usepackage{booktabs}
\usepackage{tabularx}
\usepackage{multicol}
\usepackage{multirow}
\usepackage{balance}
\usepackage{url}
\usepackage{hyperref}
\usepackage{stfloats}
\def\BibTeX{{\rm B\kern-.05em{\sc i\kern-.025em b}\kern-.08em
    T\kern-.1667em\lower.7ex\hbox{E}\kern-.125emX}}
\begin{document}

\title{ONE-MS-1 : A micro-services based network traffic dataset\\
\thanks{This work was supported in part by the EU’s HE research and innovation programme HORIZON-JU-SNS-2022 under the RIGOUROUS project (Grant No. 101095933) and by the EU's European Union’s HE Research and Innovation programme HORIZON-CL3-2022-CS-01-01 under the MIRANDA project (Grant No. 101168144). The views expressed in this contribution are those of the authors and do not necessarily represent the project nor the Commission.}
}

\author{\IEEEauthorblockN{Pedro R. Tomas}
\IEEEauthorblockA{\textit{OneSource} \\
pedro.tomas@onesource.pt}
\IEEEauthorblockA{\textit{University of Coimbra, CISUC, DEI} \\
Coimbra, Portugal \\
tomas@dei.uc.pt}
\and
\IEEEauthorblockN{Jorge Proença}
\IEEEauthorblockA{\textit{OneSource} \\
Coimbra, Portugal \\
jorge.proenca@onesource.pt}
\and
\IEEEauthorblockN{Luis Rosa}
\IEEEauthorblockA{\textit{OneSource} \\
Coimbra, Portugal \\
luis.rosa@onesource.pt}
\and
\IEEEauthorblockN{Tomás Dias}
\IEEEauthorblockA{\textit{OneSource} \\
Coimbra, Portugal \\
tomas.dias@onesource.pt}
\and
\IEEEauthorblockN{Luis Cordeiro}
\IEEEauthorblockA{\textit{OneSource} \\
Coimbra, Portugal \\
luis.cordeiro@onesource.pt}
\and
\IEEEauthorblockN{Tarik Taleb}
\IEEEauthorblockA{\textit{Faculty of Electrical Engineering} \\
\textit{and Information Technology} \\
\textit{Ruhr University Bochum}\\
Bochum, Germany \\
tarik.taleb@rub.de}
\and
\IEEEauthorblockN{Tiago Cruz}
\IEEEauthorblockA{\textit{University of Coimbra, CISUC, DEI} \\
Coimbra, Portugal \\
tjcruz@dei.uc.pt}
}
\maketitle              
\begingroup
\renewcommand{\thefootnote}{}
\footnotetext{The final publication is available at Springer via
\href{http://dx.doi.org/10.1007/978-3-032-27993-4_7}{%
\textnormal{10.1007/978-3-032-27993-4\_7}}.}
\endgroup
\begin{abstract}
The shift towards cloud-native applications has been accelerating in recent years, constituting a paradigm shift that is heavily distributed by nature, taking advantage of features such as scalability, flexibility, and high availability. However, this evolution also introduces various security challenges. From a networking perspective, the large number of interconnected components and their intricate communication patterns make detecting and mitigating traffic anomalies a complex task. 
Beyond identifying network traffic anomalies, it is also important to identify their source, as well as to be able to trust the outputs of the selected AI/ML techniques and models, which should also be resilient to attacks coming from other AI/ML models (which is common in adversarial scenarios). Nevertheless, to be able to develop such models, suitable cloud-native datasets are required, ideally accompanied by a known and comparable feature vector, which is often insufficient or nonexistent at all---to tackle this issue, this paper presents the ONE-MS-1 dataset.
\end{abstract}


\section{Introduction}
In the rapidly changing world of modern technology, the cloud-native paradigm has become a game-changing approach to software development and deployment. Based on cloud computing principles, this concept represents a significant shift in the way applications are designed, created, and managed, operating in a distributed environment where a complex infrastructure--spread across multiple geographical locations--ensures continuous service availability. The impact of these technologies is far-reaching, going beyond conventional service or application support to become enablers for the progressive softwarisation of the infrastructure itself -- this is the case for the  5G core architecture, whose requirements demand a degree of flexibility that cannot be easily reached by traditional network and service models.

Cloud-native has emerged as a response to the increasing need for agility, scalability, and resilience in today's digital landscape. It follows a set of principles and practices that maximise the benefits of cloud resources and services to develop and run applications efficiently. This is equally important for both customer service and the infrastructure, as the latter needs to keep up with the former. To achieve this, softwarized networks are essential, as traditional networks are no longer viable for these complex, distributed systems. As a result, network virtualisation is part of the solution.
Despite its advantages, the vast and distributed nature of cloud-native systems introduces several security challenges, namely due to the increased surface area that needs to be protected. Additionally, data security and privacy is also a major concern, since data is now being shared through multiple network nodes, whose connections are not always as secure and reliable as expected.


To address this issue, a recent trend focuses on exploring and assessing the feasibility of using AI/ML model approaches for network anomaly detection in microservice-based environments, which constitute the backbone of modern cloud-native systems. However, the development of such models depends on having proper datasets, which should ideally contain network traffic collected from a set of micro-services deployed within a cloud-native environment (e.g., Kubernetes). However, to the best of our knowledge, no such dataset was previously available. 
To mitigate this, a cloud-native environment was designed, implemented, and a dataset was collected. The resulting dataset is presented in this paper, and is publicly available at \cite{ONE-MS-I}. 

The remaining content of this work is structured as follows: Section \ref{section:existing-datasets} presents the most common datasets used for network anomaly detection; Section \ref{section:methodology} presents the methodology followed during the data collection process to build the dataset; Section \ref{section:dataset-description} provides the description of the ONE-MS-I dataset; Section \ref{section:dataset-evaluation} briefly mentions the dataset evaluation already conducted; Section \ref{section:conclusion} concludes this paper.

\section{Existing datasets}
\label{section:existing-datasets}
This section presents the most common datasets used for network traffic anomaly detection and/or classification, which were originally surveyed.
\subsection*{\textbf{Bot-IoT}}
The Bot-IoT dataset comprises both IoT and non-IoT traffic from a simulated smart home network environment. This dataset encompasses various attack types: Distributed Denial-of-Service (DDoS), Denial-of-Service (DoS), Reconnaissance, Operating System (OS), Service Scans, Keylogging, and Data Exfiltration \cite{bot-iot-dataset}, \cite{bot-iot-dataset-I}.

\subsection*{\textbf{NSL-KDD}}
\par The NSL-KDD dataset \cite{NSL-KDD} is a widely used cybersecurity dataset for intrusion detection research. It is an improved version of the original KDD Cup 1999 dataset, designed to address its limitations. NSL-KDD contains diverse network traffic data, including normal and various types of attack traffic, making it a valuable resource for developing and evaluating intrusion detection systems.

\subsection*{\textbf{UNSW-NB15}}
\par The UNSW-NB 15 dataset \cite{UNSW} was created by the Australian Centre for Cyber Security (ACCS) using the IXIA PerfectStorm tool in their Cyber Range Lab. The tool was used to generate a combination of real and synthetic network traffic to simulate modern normal activities and contemporary attack behaviours. The dataset includes nine types of attacks: Fuzzers, Analysis, Backdoors, DoS, Exploits, Generic, Reconnaissance, Shellcode, and Worms.

\subsection*{\textbf{CIC-IDS2017}}
\par The CIC-IDS2017 \cite{CIC-IDS2017} dataset is a widely used cybersecurity dataset designed for research and development of Network Intrusion Detection Systems (NIDS). It was created by the Canadian Institute for Cybersecurity (CIC) at the University of New Brunswick and is intended to support developing and evaluating intrusion detection algorithms and techniques. The dataset was released in 2017 and has been used by researchers and cybersecurity professionals to train and evaluate intrusion detection systems \cite{cic-ids-2017-paper}. The dataset contains data collected over 5 days, where different attacks have been conducted throughout these days.

\subsection*{\textbf{CSE-CIC-IDS2018}}
\par The CSE-CIC-IDS2018 \cite{CSE-CIC-IDS2018} dataset is the outcome of the joint work between Communications Security Establishment (CSE) and CIC institutes. The authors considered a profile-based approach during its elaboration: B-Profile and M-Profile. The former aimed at abstracting the behaviour of a group of human users to create normal network traffic patterns using machine learning and statistical analysis. This is achieved by capturing user-generated network activities, including packet size distributions, packet counts per flow, payload patterns, payload sizes, and request time distributions for different protocols. Once B-Profiles represent user behaviour, they can be used to generate genuine benign network events. The latter focused on implementing seven distinct attack scenarios, each defined based on the network topology and executed from external machines targeting the network.

\subsection*{\textbf{CIC-DDoS2019}}
\par The CIC-IDS2019 \cite{CIC-IDS2019} is a dataset developed by the CIC with a strong focus on DDoS attacks. The authors focus on two major types of DDoS attacks: Reflection-based DDoS and Exploitation-based attacks. Sharafaldin et al. \cite{cic-ids-2019-paper} suggests a taxonomy for DDoS attacks and details the elaboration of this dataset.

\subsection*{\textbf{Edge-IIoTset}}
The \textit{Edge-IIoTset Cyber Security Dataset of IoT \& IIoT} \cite{IIoT-dataset} is a dataset collected from a custom IoT testbed, composed of several IoT devices, edge/fog nodes, and industrial components communicating over common application and industrial protocols (e.g., HTTP/HTTPS, DNS, MQTT, SSH/Telnet, and Modbus/TCP). The benign activity was generated using scripted routines and human-in-the-loop interactions to emulate realistic device-to-device and user-driven workloads, thereby capturing temporal usage patterns, service interactions, and flow-level dynamics. The attack network traffic was produced via multi-stage attack campaigns spanning reconnaissance (e.g., ARP/IP sweeps and service enumeration), denial-of-service (DoS) and distributed denial-of-service (DDoS) variants, brute-force authentication attempts against remote services, web application exploits (e.g., injection and command execution), botnet-like scanning and flooding behaviors, spoofing/man-in-the-middle techniques (e.g., ARP/DNS manipulation), and IIoT protocol abuses targeting industrial function codes and writing operations.

Table \ref{table:datasets-summary} presents a summary of the datasets previously described. Such datasets are not suitable for the problem at hand since none of them are tailored to micro-services paradigm, several of them have been criticised (due to repeated features, missing data, etc) \cite{critic-ids17}, \cite{critic-edgeiiot}, \cite{critic-several-datasets}. Also, the majority of them do not follow the same feature vector, which makes very challenging any comparison between different ML approaches evaluated with different datasets, ultimately contributing to an increased barrier when it comes to the adoption of ML algorithms in real/production environments.

\begin{table*}[b]
  \centering
    \caption{Datasets Overview}
    \label{table:datasets-summary}
    \resizebox{\linewidth}{!}{
\begin{tabular}{cccc}

    Dataset & Year & Attacks & Samples \\ \toprule
    \multirow{2}{*}{\parbox{1.5cm}{NSL-KDD}} & \multirow{2}{*}{\parbox{0.7cm}{2009}} & \multirow{2}{*}{\parbox{10cm}{SoS; Probe; User to Root (U2R); Remote to Local (R2L)}} & \multirow{2}{*}{\parbox{2,5cm}{Normal: 1033372\\Malicious: 4176086}}   \\
                           &                     &  \\ \midrule
    \multirow{2}{*}{\parbox{1.5cm}{UNSW-NB15}} & \multirow{2}{*}{\parbox{0.7cm}{2015}} & \multirow{2}{*}{\parbox{10cm}{Fuzzers; Analysis; Backdoors; DoS; Exploits; Generic; Reconnaissance; Shellcode; Worms}} & \multirow{2}{*}{\parbox{2,5cm}{Normal: 67343\\Malicious: 2472702}}   \\
                           &                     &  \\ \midrule
    \multirow{3}{*}{\parbox{1.5cm}{CIC-IDS2017}} & \multirow{3}{*}{\parbox{0.7cm}{2017}} & \multirow{3}{*}{\parbox{10cm}{Brute Force; DoS (slowloris, Slowhttptest, Hulk, Goden-Eye), Heartbleed Port 444; Web Attack (Brute Force, XSS, SQL injection), Infiltration (Dropbox download, Cool disk - MAC), Portscan + Nmap; Botnet ARES, Port Scan, DDoS LOIT}} & \multirow{3}{*}{\parbox{2,5cm}{Normal: 2273097\\Malicious: 557679}}   \\
                           &                     &  \\
                           &                     &  \\
                          \midrule
    \multirow{4}{*}{\parbox{1.5cm}{CSE-CIC-IDS2018}} & \multirow{4}{*}{\parbox{0.7cm}{2018}} & \multirow{4}{*}{\parbox{10cm}{FTP-BruteForce, SSH-Bruteforce; DoS-GoldenEye, DoS-Slowloris; DoS-SlowHTTPTest, DoS-Hulk; DDoS attacks-LOIC-HTTP, DDoSLOIC-UDP; DDOS-LOIC-UDP, DDOS-HOIC; Brute Force-Web, Brute Force-XSS, SQL Injection; Infiltration; Botnet}} & \multirow{4}{*}{\parbox{2,5cm}{Normal: 4060498478\\Malicious: 2711134}}   \\
                           &                     &  \\
                           &                     &  \\
                           &                     &  \\\midrule
    \multirow{2}{*}{\parbox{1.5cm}{CIC-IDS2019}} & \multirow{2}{*}{\parbox{0.7cm}{2019}} & \multirow{2}{*}{\parbox{10cm}{DoS against (DNS, LDAP, NetBIOS, NTP, SNMP, SSDP, UDP); Syn; TFTP; UDPLag}} & \multirow{2}{*}{\parbox{2,5cm}{Normal: 57416\\Malicious: 50005708}}   \\
                           &                     &  \\ 
                           \midrule
    \multirow{3}{*}{\parbox{1.5cm}{Edge-IIoTset}} & \multirow{3}{*}{\parbox{0.7cm}{2023}} & \multirow{3}{*}{\parbox{10cm}{Backdoor, DDoS\_HTTP, DDoS\_ICMP, DDoS\_TCP, DDoS\_UDP, Fingerprinting, MITM, Password, Port\_Scanning, Ransomware, SQL\_injection, Uploading, Vulnerability\_scanner, XSS}} & \multirow{3}{*}{\parbox{2,5cm}{Normal: 11223940\\Malicious: 9728708}}   \\
                           &                     &  \\
                           &                     &  \\
    \bottomrule

\end{tabular}
}
\end{table*}

\section{Methodology}
\label{section:methodology}
This section describes the steps taken to create the dataset presented in this paper, namely the scenario description, the data collection process and the attack description.
\subsection{Environment Description}
The dataset hereby presented originated from the Mobitrust platform, a micro-service oriented Public Protection and Disaster Relief (PPDR) application \cite{mobitrust} designed to assist first responder crews in disaster relief and incident response efforts. 

\begin{figure}[h]  
\centering
\includegraphics[width=0.35\textwidth]{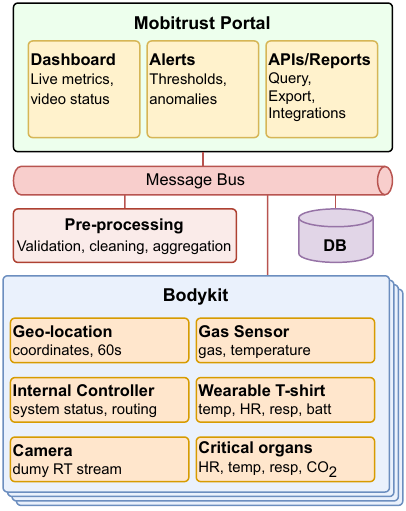} 
\caption{Mobitrust devices and sensors}
\label{fig:mobitrust-set-up}
\end{figure}

Ten simulated devices were utilised in the experiment, each collecting data from six different IoT sensors: a geo-location sensor, gas sensor, internal controller, wearable T-shirt sensor, camera sensor, and critical organs sensor. The geo-location sensor updated coordinates every 60 seconds, while the gas sensor measured gas concentrations and temperature every second. The smart T-shirt sensor replicated data from a Hexoskin T-shirt \cite{hexoskin}, capturing metrics such as temperature, heart rate, respiratory rate, and battery levels. The camera sensor simulated real-time video streaming using a dummy file. The critical organs sensor monitored parameters like heart rate, body temperature, respiratory rate, carbon dioxide levels, and battery status, which in a practical setting would be gathered by a Bitalino device \cite{bitalino}. All generated data was transmitted to the internal Mobitrust message bus, then it underwent for pre-processing and storage in a database before being forwarded to the Mobitrust Portal. Figure \ref{fig:mobitrust-set-up} presents the disposition of Mobitrust devices and sensors, which comprise the data origin.

\subsection{Data Collection}
\begin{figure}[h]  
\centering
\includegraphics[width=0.5\textwidth]{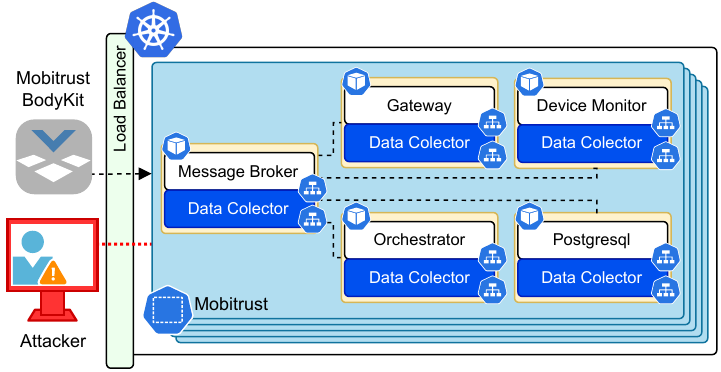} 
\caption{Data collection}
\label{fig:data-collection-env}
\end{figure}

Considering the micro-services paradigm, the data was collected from several (albeit similar) Mobitrust deployments in a dedicated namespace part of a Kubernetes cluster \cite{k8s}, with the help of a sidecar component in charge of collecting the data being deployed next to each of the components considered for the data collection. Figure \ref{fig:data-collection-env} represents the components distribution used during the data collection. 

The data was collected using the Python NFStream \cite{nfstream} library in conjunction with a custom plugin, aiming to obtain the data in the same feature-vector as of CIC-IDS2017. The data present in CIC-IDS2017 was collected with the CICFlowMeter tool \cite{cic-flow-meter}, yet, this tool presents several limitations for containerised environments, like the need for root permissions and still premature python package version available (at the time of data collection). As such, an effort was conducted to map the features provided by the NFStream library and the ones present in CIC-IDS2017, having existed the need to calculate some of the features as a result of arithmetic operations evolving the native metrics provided by NFStream. A complete mapping between the CIC-IDS2017 features and the ones present in ONE-MS-I is present in the dataset documentation \cite{ONE-MS-I}.

Furthermore, Table \ref{table:training-times} presents the different periodic intervals considered while collecting the data. Single and cumulative scenarios were considered. For both type of scenarios, normal data was collected during the specified time, followed by the execution of the attack and respective data collection. The existence of single and cumulative scenarios was related to the exploration of the cumulative effect on the AI/ML classification performance (\textit{training+attack} Vs \textit{training+training+attack}).
\begin{table}[!ht]
\footnotesize
    \centering
\caption{Data collection intervals}
\resizebox{0.4\columnwidth}{!}{
    \begin{tabular}{cccccc}
    \hline
    Single  & Cumulative \\ \toprule
    1h      & 1h+1h      \\
    2h      & 2h+2h      \\
    4h      & 4h+4h      \\
    6h      & 6h+6h      \\
    8h      & 8h+8h      \\\bottomrule
    \end{tabular}
    }
    \label{table:training-times}
    
\end{table}
\subsection{Attack description}

Three types of attacks were simulated against the Mobitrust services: DDOS, Brute Force and SQL Injection. The first was conducted with the mqtt-stresser \cite{mqtt-stesser} tool and targeted the Mobitrust \textit{message-broker} component, whilst the second and the third both targeted the application \textit{mt-gateway} component and were conducted with \textit{curl}\cite{curl}, recurring to a set of most common usernames and passwords, as well as to recurring commands attempted during SQL Injection.

\section{Dataset description}
\label{section:dataset-description}
The data was collected from five Mobitrust components: Gateway, Message Broker, Device Monitor, Orchestrator, and Postgresql.

Table \ref{table:dataset} presents the dataset overview, by detailing the number of normal and malicious flows for each of the scenarios. In total, data was collected for 10 different intervals. Naturally, malicious flows are only available for the Gateway and Message-Broker components, as these were the ones targeted by the attacks.
This dataset \cite{ONE-MS-I-paper}, \cite{ONE-MS-I} is publicly available and its structure is as follows: on the root folder, 10 folders exist corresponding to the 10 data collection intervals; within each, 5 folders exist corresponding to the 5 components involved; lastly, within each component related folder, there is a \textit{training.csv} file and a \textit{data.csv} file. The first corresponds to the data collected until the periodic data interval collection (e.g., 1h), while the second corresponds to the data collected afterwards, including the network traffic generated by the attacks.

\begin{table}[h!]
\centering
\caption{ONE-MS-I overview}
\resizebox{\columnwidth}{!}{
\begin{tabular}{c c c c}\toprule
Training time & Component & Normal Flows & Malicious Flows \\ 
\midrule
\multirow{5}{*}{1h} & gateway & 8802 & 2770 \\ 
    & message & 6894 & 4098 \\ 
    & monitor & 3458 & 0 \\ 
    & orchestrator & 6602 & 0 \\
    & postgresql & 11112 & 0 \\ \midrule 
\multirow{5}{*}{1h+1h} & gateway & 11319 & 2787 \\
    & message & 12663 & 4031 \\
    & monitor & 4441 & 0 \\ 
    & orchestrator & 8751 & 0 \\
    & postgresql & 13993 & 0 \\ \midrule 
\multirow{5}{*}{2h} & gateway & 10491 & 2777 \\
    & message & 19846 & 4098 \\ 
    & monitor & 21 & 0 \\ 
    & orchestrator & 11144 & 0 \\ 
    & postgresql & 15603 & 0 \\ \midrule 
\multirow{5}{*}{2h+2h} & gateway & 14909 & 2775 \\ 
    & message & 28135 & 3781 \\ 
    & monitor & 6300 & 0 \\ 
    & orchestrator & 22136 & 0 \\ 
    & postgresql & 27109 & 0 \\ \midrule 
\multirow{5}{*}{4h} & gateway & 14962 & 2809 \\ 
    & message & 15147 & 4084 \\ 
    & monitor & 7091 & 0 \\ 
    & orchestrator & 13740 & 0 \\ 
    & postgresql & 20108 & 0 \\ \midrule 
\multirow{5}{*}{4h+4h} & gateway & 24300 & 2798 \\ 
    & message & 25447 & 4098 \\ 
    & monitor & 13782 & 0 \\
    & orchestrator & 25464 & 0 \\ 
    & postgresql & 34543 & 0 \\ \midrule 
\multirow{5}{*}{6h} & gateway & 19797 & 2756 \\ 
    & message & 25921 & 4047 \\ 
    & monitor & 27 & 0 \\ 
    & orchestrator & 16938 & 0 \\ 
    & postgresql & 25197 & 0 \\ \midrule 
\multirow{5}{*}{6h+6h} & gateway & 33202 & 2761 \\ 
    & message & 39210 & 4083 \\
    & monitor & 19130 & 0 \\
    & orchestrator & 33671 & 0 \\
    & postgresql & 45912 & 0 \\ \midrule 
\multirow{5}{*}{8h} & gateway & 24504 & 2789 \\
    & message & 43179 & 4093 \\ 
    & monitor & 11319 & 0 \\ 
    & orchestrator & 29287 & 0 \\ 
    & postgresql & 37946 & 0 \\ \midrule
\multirow{5}{*}{8h+8h} & gateway & 42633 & 2791 \\ 
    & message & 46587 & 4098 \\
    & monitor & 25494 & 0 \\ 
    & orchestrator & 38692 & 0 \\
    & postgresql & 54656 & 0 \\ \bottomrule 
\end{tabular}
}
\label{table:dataset}
\end{table}

\section{Dataset relevance}
\label{section:dataset-relevance}
The ONE‑MS‑I dataset introduces key differentiators when compared to other intrusion anomaly datasets (Table \ref{table:datasets-summary}). Traffic is generated in a cloud-native microservice architecture, while most alternatives, including NSK‑KKD, CIC‑IDS2017, and others model monolithic system traffic,  except for Edge‑IIoTset, which targets IoT/Edge domains. Compatibility with the CIC-IDS2017 feature vector supports direct reuse, benchmarking model interoperability, while providing bidirectional features that reflect communication patterns.
At the microservice level, the dataset provides fine-grained observability, temporal variability, and real-world, separable traffic traces. Attack distribution is realistic: the message-broker service is the main target, comprising 59\% of all attack network flows, reflecting the high DDoS exposure of modern asynchronous communication enablers (e.g., MQTT, Kafka). The gateway functions as a multi-source attack aggregation layer, whereas all other services preserve clean normal-operation flows, forming a strong baseline for unsupervised anomaly detection, where models infer deviations from normal behaviour.
Compared to highly imbalanced datasets such as CIC‑IDS2019 and CSE‑CIC‑IDS2018, ONE-MS-I reduces the percentage of attacks with a higher share of normal microservice flows. ONE-MS-I has 93\% of normal flows and 7\% of malicious flows, providing over 1 million flows, less than CIC-IDS2017 and CSE-CIC-IDS2018, although it reflects a realistic production environment and attack rate. Traffic is TCP-centric, excluding obsolete or niche protocols, and port assignments follow standard service conventions across both attacked and non-attacked micro-services, ensuring deployment realism and consistency.

\section{Dataset evaluation}
\label{section:dataset-evaluation}
\subsection{Methodology}
\begin{figure}[h]  
\centering
\includegraphics[width=0.5\textwidth]{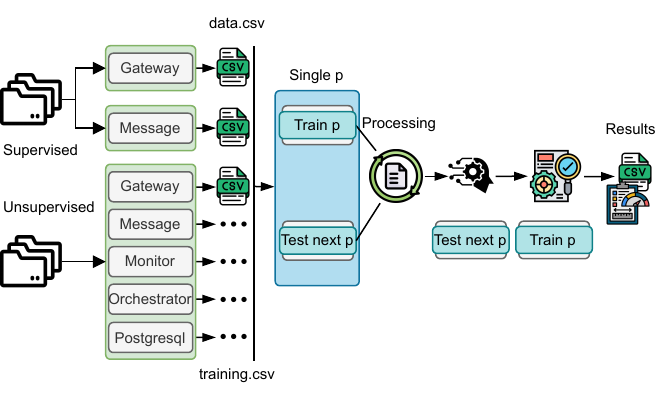} 
\caption{Evaluation methodology}
\label{fig:evaluation-methodology}
\end{figure}

Aiming to validate the usability of this dataset, a thorough assessment was conducted using 28 SoA algorithms. The overall evaluation methodology is presented in Figure \ref{fig:evaluation-methodology}.

The complete set of evaluated algorithms was: Random Forest, XGBoost, SVM, K-means, Decision Trees, Naïve Bayes, CART, KNN, AdaBoost, Linear Regression, Logistic Regression, LightGBM, Extra Trees, Improved Adaptive Random Forest, CNN, Autoencoders, LSTM, Multi-Layer Perceptron, Transformer Encoder, Error-Resilient RNN, FusionNet, FS-Net, GRU, ResNet, EfficientNet, Ladder Network, ST-Graph, and Deep Dictionary Learning.

The supervised approaches were evaluated for the micro-services where both normal and attack data was collected (e.g., message-broker, gateway), whereas unsupervised approaches were evaluated for all the components. Moreover, during the training and testing phase - always conducted for data coming from the same micro-service component - each algorithm was trained for data regarding period p and tested with the next period (i.e., SVM was trained with data for period 1h and evaluated with data for 2h period).

\subsection{Results}
Considering the high number of possible combinations between algorithms, micro-services and training periods, the results presented in this paper were grouped by algorithm classification performance, considering the \textit{F1-Score} and \textit{Accuracy} as evaluation metrics for the supervised approaches, whereas \textit{FPR} and \textit{Accuracy} were chosen to evaluate the unsupervised approaches. Moreover, the complete list of obtained results is available at \cite{}.

The experimental results demonstrate the superiority of supervised learning methods over unsupervised approaches in terms of both predictive performance and stability. As shown in Table~\ref{tab:supervised_results}, tree-based and gradient boosting algorithms, particularly LightGBM, XGBoost, and Random Forest, consistently achieving the highest F1-scores and accuracies, with minimal variance across folds, indicating strong generalisation capabilities. Neural architectures such as Transformer, ERRN, and ResNet also present competitive performance, although with slightly increased variability, suggesting sensitivity to initialisation and hyperparameter settings. Traditional methods, including Naive Bayes and simple recurrent networks (LSTM, DeepDictLearning), exhibit lower and less stable performance, underscoring their applicability in the considered dataset.

For unsupervised learning (Tables~\ref{tab:unsuperanvised_results} and \ref{tab:unsupervised_best}), the overall performance is substantially lower, as expected in the absence of labelled data. K-Means achieves the best trade-off between false positive rate (FPR) and accuracy at the aggregate level (FPR = 0.025, Accuracy = 0.931), whereas more complex models such as autoencoders and FSNet show higher variability. Service-specific analysis indicates that FSNet outperforms K-Means in untacked micro-services (Monitor, Orchestrator, PostgreSQL), achieving FPRs below 0.02 and accuracies exceeding 0.98. These results highlight that unsupervised methods can be effective when tailored to specific service characteristics or environment requirements and available knowledge.

In summary, the findings confirm that supervised algorithms are the preferred choice in scenarios with available labels, providing near-perfect predictive performance, whereas unsupervised techniques remain a viable option for service-level anomaly detection under label scarcity, provided their limitations and variability are carefully considered.

\begin{table*}[!t]
\centering
\caption{Supervised Learning Algorithms Performance}
\label{tab:supervised_results}
\small
\begin{tabular}{@{}lcc lcc@{}}
\toprule
\textbf{Algorithm} & \textbf{F1-Score} & \textbf{Accuracy} &
\textbf{Algorithm} & \textbf{F1-Score} & \textbf{Accuracy} \\
\midrule
LightGBM      & $0.996 \pm 0.006$ & $0.999 \pm 0.001$ &
AdaBoost      & $0.983 \pm 0.033$ & $0.996 \pm 0.009$ \\
XGBoost       & $0.994 \pm 0.010$ & $0.998 \pm 0.003$ &
Extra Trees   & $0.981 \pm 0.027$ & $0.995 \pm 0.007$ \\
Transformer   & $0.988 \pm 0.017$ & $0.997 \pm 0.004$ &
CART          & $0.979 \pm 0.032$ & $0.994 \pm 0.008$ \\
Random Forest & $0.988 \pm 0.022$ & $0.997 \pm 0.005$ &
EfficientNet  & $0.977 \pm 0.029$ & $0.994 \pm 0.007$ \\
ERRN          & $0.987 \pm 0.015$ & $0.996 \pm 0.004$ &
FusionNet     & $0.977 \pm 0.034$ & $0.994 \pm 0.008$ \\
ResNet        & $0.987 \pm 0.017$ & $0.997 \pm 0.004$ &
STGraph       & $0.977 \pm 0.037$ & $0.994 \pm 0.009$ \\
\cmidrule(lr){1-3} \cmidrule(lr){4-6}
SVM           & $0.974 \pm 0.036$ & $0.993 \pm 0.008$ &
Logistic Reg. & $0.965 \pm 0.054$ & $0.990 \pm 0.013$ \\
GRU           & $0.970 \pm 0.032$ & $0.992 \pm 0.008$ &
MLP           & $0.964 \pm 0.052$ & $0.990 \pm 0.013$ \\
DT (ID3)      & $0.954 \pm 0.057$ & $0.989 \pm 0.011$ &
CNN           & $0.942 \pm 0.074$ & $0.983 \pm 0.022$ \\
Linear Reg.   & $0.944 \pm 0.072$ & $0.984 \pm 0.019$ &
Naive Bayes   & $0.915 \pm 0.203$ & $0.960 \pm 0.101$ \\
LSTM          & $0.834 \pm 0.343$ & $0.973 \pm 0.039$ &
DeepDictLrn.  & $0.834 \pm 0.274$ & $0.968 \pm 0.041$ \\
\bottomrule
\end{tabular}
\vspace{-2mm}
\end{table*}

\begin{table}[!t]
\centering
\caption{Unsupervised Learning Algorithms Performance}
\label{tab:unsupervised_results}
\small
\begin{tabular}{@{}lcc@{}}
\toprule
\textbf{Algorithm} & \textbf{FPR} & \textbf{Accuracy} \\ 
\midrule
K-Means & $0.025 \pm 0.037$ & $0.931 \pm 0.077$  \\
Autoencoder & $0.058 \pm 0.057$ & $0.919 \pm 0.094$ \\
k-NN & $0.083 \pm 0.117$ & $0.894 \pm 0.118$ \\
FSNet & $0.125 \pm 0.209$ & $0.884 \pm 0.174$ \\
\bottomrule
\end{tabular}
\vspace{-2mm}
\end{table}

\begin{table}[!t]
\centering
\caption{Unsupervised Learning Best Algorithm per Service}
\label{tab:unsupervised_best}
\small
\begin{tabular}{@{}lccc@{}}
\toprule
\multirow{2}{*}{\textbf{Algorithm}} &
\multicolumn{3}{c}{\textbf{Service}} \\
\cmidrule(lr){2-4}
& \textbf{Name} & \textbf{FPR} & \textbf{Accuracy} \\
\midrule
K-Means & Gateway      & \textbf{0.008} & 0.845 \\
K-Means & Message      & \textbf{0.075} & 0.850 \\
FSNet   & Monitor      & \textbf{0.018} & 0.982 \\
FSNet   & Orchestrator & \textbf{0.007} & 0.993 \\
FSNet   & PostgreSQL   & \textbf{0.007} & 0.993 \\
\midrule
K-Means & \textit{Overall} & 0.025 & 0.931 \\
\bottomrule
\end{tabular}
\vspace{-2mm}
\end{table}

\begin{table}[!t]
\centering
\caption{Top Supervised Algorithms by Service}
\label{tab:supervised_by_service_top}
\small
\begin{tabular}{@{}lcc@{}}
\toprule
\textbf{Algorithm} & \textbf{Gateway} & \textbf{Message} \\ 
\midrule
LightGBM & \textbf{0.993} & 0.998 \\
XGBoost & 0.988 & \textbf{0.999} \\
ERRN & \textbf{0.983} & 0.991 \\
Transformer & 0.980 & \textbf{0.996} \\
ResNet & \textbf{0.980} & 0.994 \\
Extra Trees & \textbf{0.978} & 0.985 \\
RF & 0.976 & \textbf{0.999} \\
AdaBoost & 0.968 & \textbf{0.999} \\
CART & 0.967 & \textbf{0.992} \\
EfficientNet & 0.963 & \textbf{0.991} \\
\midrule
\textit{Mean} & 0.978 & 0.995 \\
\bottomrule
\end{tabular}
\vspace{-2mm}
\end{table}

\section{Conclusion}
\label{section:conclusion}
The prompt identification of network traffic anomalies (either caused by faulty components or by malicious parts) is of paramount importance in any computer system, but especially in those that present a distributed nature, like cloud-native ones. In addition, making the bridge between academic and enterprise environments is required so the academic research can be used to impulse the evolution of research environments. 

This paper presented a review of the commonly used datasets for network anomaly detection found in the literature. Despite this, none of those are tailored for cloud-native applications, namely for micro-services paradigms. To mitigate this, this paper presents the ONE-MS-I, a micro-services based network traffic dataset, publicly available. This dataset relevance is discussed, and its feasibility for the task at hand is analysed with the evaluation of 28 SoA algorithms over its data.

Lastly, from the conducted evaluation, it is possible to conclude that supervised approaches outperform unsupervised ones and remain the optimal choice for network traffic anomaly detection, as long as labelled data is available. Since in realistic environments this is often not the case, unsupervised approaches remain a valid alternative, even with a potential slightly reduced classification performance.


%
%
%
%

\balance
\bibliographystyle{unsrt}
\bibliography{references}

\end{document}